\documentclass[aps,prc,onecolumn,12pt,tightenlines,notitlepage,groupedaddress,longbibliography]{revtex4-2}
\usepackage{caption}

\usepackage{amsmath,amssymb,amsfonts}
\usepackage[T1]{fontenc}
\usepackage{graphicx}
\usepackage{array}
\usepackage{tikz}
\usetikzlibrary{arrows.meta}
\newcolumntype{L}{>{\centering\arraybackslash}p{3cm}}
\usepackage{adjustbox}
\usepackage{multirow}

\usepackage{subcaption}
\usepackage{booktabs}
\usepackage{braket}

\begin{document}

\title{Detecting Rabi ordinary-mirror ($n$--$n'$) neutron oscillations under oscillatory magnetic fields}


\author{Coren Hughes}
\email[]{corenhughes@gmail.com}
\author{Wanpeng Tan}
\email[]{wtan@nd.edu}
\affiliation{Department of Physics and Astronomy, Institute for Structure and Nuclear Astrophysics (ISNAP), University of Notre Dame, Notre Dame, Indiana 46556, USA}

\date{\today}

\begin{abstract}
Mirror-matter theories extend the Standard Model with a hidden sector of particles and have been proposed to address open problems such as the nature of dark matter and the matter--antimatter asymmetry. In one phenomenological model, proposed also to explain the neutron-lifetime anomaly, ordinary and mirror neutrons mix with a mass-eigenstate splitting of a few $\mu$eV. Detecting $n \leftrightarrow n'$ conversion through static-field resonance would then require fields of order $100\,\mathrm{T}$, far above the fields used in existing searches. We derive the Rabi resonance condition for the two-level $n$-$n'$ system driven by an oscillatory magnetic field and show that resonance occurs at GHz frequencies set by the mass splitting, so that millitesla-scale fields can produce substantial conversion. Building on existing ultracold-neutron (UCN) storage experiments and birdcage (BC) resonators, we propose an experiment in which the much larger lifetime anomalies can be measured as the driving frequency is scanned. For the geometry considered here, Monte Carlo simulations of neutron trajectories and $n$-$n'$ evolution predict a resonant reduction of over 100 seconds in the apparent storage lifetime for a $10\,\mathrm{mT}$ drive within $\pm70\,\mathrm{kHz}$ of the resonance. Our simulations also predict characteristic non-exponential decay, providing an additional signature of $n$-$n'$ conversion, demonstrating how this method could probe a regime of the mirror sector that is inaccessible to static-field searches.
\end{abstract}

\maketitle

\bigskip

\section{Introduction\label{intro}}

The nature of dark matter and the origin of the matter–antimatter asymmetry remain fundamental unresolved questions in physics. Mirror-matter theories offer one such framework, postulating a hidden sector of particles related to those of the ordinary sector \cite{Kobzarev:1966qya,Foot1991}. The limited interactions between the sectors make mirror matter difficult to detect experimentally. In models that permit ordinary--mirror neutron mixing, $n$-$n'$ transitions provide a possible laboratory probe \cite{BerezhianiBento2006}. Here, we investigate whether oscillatory magnetic fields can enhance these transitions through resonant driving and produce a frequency-dependent signal in neutron storage measurements.

The mirror-matter hypothesis originated in an attempt to reconcile parity violation in the observed particle sector with a symmetry of the underlying theory. Kobzarev, Okun, and Pomeranchuk proposed an early formulation in which ordinary and mirror particles share gravitational interactions but are decoupled in their strong and electromagnetic interactions \cite{Kobzarev:1966qya}. Subsequent developments included the parity-symmetric extension of the Standard Model constructed by Foot, Lew, and Volkas \cite{Foot1991}. 

Berezhiani and Bento investigated experimentally accessible neutron--mirror-neutron oscillations, $n$-$n'$, for mass-degenerate particles \cite{BerezhianiBento2006}. A neutron that converts into a mirror neutron would no longer be detected through ordinary interactions. In a neutron storage experiment, this conversion could therefore appear as an additional loss channel, while subsequent conversion back into an ordinary neutron could produce a regeneration signal.

Experimental searches have used magnetic fields to enhance conversion and have tested models that employ explicit cross-sector interactions as the mixing mechanism. A high-sensitivity search at the PSI ultracold neutron source scanned static fields over \(5 < B < 109\,\mu\mathrm{T}\) and found no evidence of anomalous neutron losses \cite{Ayres2026}. A subsequent PSI analysis considered nonzero ordinary--mirror mass differences, reporting constraints for mass-difference energies of \(0.3\)--\(22\,\mathrm{peV}\) using fields between \(5\) and \(360\,\mu\mathrm{T}\) \cite{AyresMassSplitting2026}. At the Spallation Neutron Source (SNS), neutron regeneration searches tested a proposed explanation for the discrepancy between neutron lifetimes measured in beam and storage experiments \cite{Yue2013,Gonzalez2021}. Berezhiani proposed that neutron--mirror-neutron conversion in the magnetic field of a beam experiment could reduce the number of detected beta-decay protons, making the inferred neutron lifetime longer than its true value \cite{Berezhiani2019}. The initial SNS search did not find evidence of regeneration and excluded the parameter region required by this explanation \cite{Broussard2022}. A later SNS search improved the constraints on ordinary--mirror neutron mixing for mass-difference energies between \(0.1\) and \(1000\,\mathrm{neV}\) \cite{MirrorNeutronSNS2024}. These searches constrain mixing within the scenarios tested, but do not address the periodically driven neutron storage dynamics considered here.

Here, we consider the phenomenological model proposed by Tan \cite{tan2019} where cross-sector gauge interactions are absent and the ordinary--mirror mixing mechanism is provided solely by spontaneous breaking of mirror symmetry that introduces a small mass splitting. In this model, the ordinary and mirror neutron states are superpositions of two mass eigenstates, similar to neutrinos. Their evolution is described by a mixing angle \(\theta\) and a mass-eigenstate splitting \(\Delta m\). This model has been proposed as a possible explanation for the neutron-lifetime discrepancy as well as the dark matter puzzle \cite{tan2019} and the baryon asymmetry origin \cite{tan2019c}. For the splitting range \(\Delta m c^2 = 3\)--\(12\,\mu\mathrm{eV}\) \cite{tan2023a}, static resonance requires fields of approximately \(50\)--\(200\,\mathrm{T}\), well above the PSI and SNS scan ranges.

It is not trivial to produce such high magnetic fields in a laboratory. A DC field of \(45.5\,\mathrm{T}\) has been demonstrated using a high-temperature superconducting insert within a resistive background magnet \cite{hahn2019}. Higher fields have been generated at specialized pulsed-field facilities, such as the National High Magnetic Field Laboratory at LANL \cite{nguyen2016}, but their short duration and limited repetition rate make them challenging tools for obtaining conclusive experimental evidence of ordinary--mirror neutron conversion. This motivates the Rabi-driving approach investigated here, which uses a much weaker oscillatory field to access resonance.

Rabi oscillations describe coherent oscillations of state populations in a driven two-level system, with resonant driving that enhances population transfer. Their magnetic-resonance treatment originates in Rabi's calculation of transitions in a rotating magnetic field \cite{rabi1937}. Rabi, Zacharias, Millman, and Kusch subsequently demonstrated a molecular-beam resonance method to measure nuclear magnetic moments using an oscillatory magnetic field \cite{Rabi1938}. Related methods are used in neutron radio-frequency resonance spin flippers, where an applied field drives transitions between neutron spin states \cite{NeutronResonanceFlipper2020}.

Resonantly driven transfer into hidden neutron states has been investigated in braneworld models, where particles are confined to hypersurfaces, called branes, embedded in a higher-dimensional spacetime \cite{Brax2003}. Sarrazin and Petit studied Rabi-like neutron transfer between visible and hidden branes through a magnetic-vector-potential coupling and proposed an experimental approach using laser frequency combs \cite{SarrazinPetit2011}.

In this work, we investigate Rabi oscillations between ordinary and mirror neutrons driven by an oscillatory magnetic field. We derive the resonance condition and examine how these oscillations could be used in a Ultra Cold Neutron (UCN) storage experiment, with a high-frequency birdcage resonator providing the driving field. We propose an experiment that builds on existing resonator and UCN spin-flipper designs \cite{hayes1985,holley2012,ALTENHOF2024107788}. Numerical simulations of neutron trajectories and ordinary--mirror evolution are then used to predict the apparent storage lifetime as the field amplitude and frequency are varied, illustrating how rabi-oscillations could provide a probe of the mirror universe.

\section{$n$--$n'$ oscillations and Rabi resonance\label{rabi}}

In the newly proposed $n$-$n'$ oscillation model \cite{tan2019,tan2023a}, in a way similar to the model of ordinary neutrino oscillations due to family or generation mixing \cite{giunti2007a}, the unitary mixing between ordinary and mirror neutrons can be defined as,
\begin{equation}\label{eq_umix}
\begin{pmatrix}
\psi_n \\
\psi_{n\prime}
\end{pmatrix} = 
\begin{pmatrix}
\cos \theta & \sin \theta \\
-\sin \theta & \cos \theta
\end{pmatrix}
\begin{pmatrix}
\psi_{n1} \\
\psi_{n2}
\end{pmatrix}
\end{equation}
where $\psi_n$ and $\psi_{n\prime}$ are on the mirror basis, $\psi_{n1}$ and $\psi_{n2}$ are on the mass basis, and $\theta$ is the mixing angle.

The time evolution of $n$-$n'$ oscillations in the mirror representation obeys the Schr\"{o}dinger equation,
\begin{equation}\label{eq_sch}
i\frac{\partial}{\partial t}\begin{pmatrix}
\psi_n \\
\psi_{n\prime}
\end{pmatrix}
= H \begin{pmatrix}
\psi_n \\
\psi_{n\prime}
\end{pmatrix}
\end{equation}
where natural units ($\hbar=c=1$) are used for simplicity, the Hamiltonian $H$ for oscillations in vacuum can be easily obtained as,
\begin{equation}\label{eq_ham0}
H_0=\frac{\Delta_{nn'}}{2} \begin{pmatrix}
-\cos2\theta & \sin2\theta \\
\sin2\theta & \cos2\theta
\end{pmatrix}
\end{equation}
and hence the probability of $n$-$n'$ oscillations in vacuum is \cite{tan2019},
\begin{equation}\label{eq_prob}
P_{nn'}(t) = \sin^2(2\theta) \sin^2(\frac{1}{2}\Delta_{nn'} t).
\end{equation}
Here $\sin^2(2\theta)$ denotes the mixing strength of about $0.9$--$2\times 10^{-5}$ \cite{tan2019,tan2020d}, and $t$ is the propagation time, assumed to be much shorter than the neutron $\beta$-decay lifetime for the convenience of the following discussion. $\Delta_{nn'} = m_{n2} - m_{n1}$ is the small mass difference of the two mass eigenstates in a possible range of $10^{-6} \text{--} 10^{-5}$ eV \cite{tan2019c,tan2020d}, leading to an intrinsic oscillation time scale of nanoseconds. Note that the equation is valid even for relativistic neutrons, and in this case, $t$ is the proper time in the particle's rest frame.

If neutrons travel in a medium like ordinary magnetic fields that mirror neutrons do not interact with, the oscillations can be affected by the following effective interaction term,
\begin{equation}\label{eq_hami}
 H_I=\begin{pmatrix}
V_\text{eff}=-\vec{\mu}_N \cdot \vec{B} & 0 \\
0 & 0
\end{pmatrix}.
\end{equation}
where $\mu_N\simeq -6\times 10^{-8}$ eV/T is neutron's magnetic moment. Therefore, the modified in-medium Hamiltonian can be written as,
\begin{equation}\label{eq_hamm}
H_M=\frac{\Delta_{nn'}}{2} \begin{pmatrix}
-\cos2\theta+V_\text{eff}/\Delta_{nn'} & \sin2\theta \\
\sin2\theta & \cos2\theta-V_\text{eff}/\Delta_{nn'}
\end{pmatrix}.
\end{equation}

In general, we can numerically solve the Schr\"{o}dinger equation as in Eq. \ref{eq_sch} with the time-dependent effective potential $V_\text{eff}(t)$. On the mirror basis, we can obtain the evolution of the wavefunction as follows,
\begin{eqnarray}\label{eq_sch2}
\dfrac{\partial^2 \psi_n(t)}{\partial t^2} + \left( \frac{\Delta_{nn'}^2}{4} \left( \left(\cos 2\theta - \frac{V_\text{eff}(t)}{\Delta_{nn'}}\right)^2 + \sin^2 2\theta \right) + \frac{i}{2} \frac{\partial V_\text{eff}(t)}{\partial t} \right) \psi_n(t) &=& 0 \nonumber \\
\dfrac{\partial^2 \psi_{n'}(t)}{\partial t^2} + \left( \frac{\Delta_{nn'}^2}{4} \left( \left(\cos 2\theta - \frac{V_\text{eff}(t)}{\Delta_{nn'}}\right)^2 + \sin^2 2\theta \right) - \frac{i}{2} \frac{\partial V_\text{eff}(t)}{\partial t} \right) \psi_{n'}(t) &=& 0
\end{eqnarray}
where $V_\text{eff}$ can be replaced with the time dependent magnetic field $B(t)$. Eq. \ref{eq_sch2} can then be numerically solved using the so-called Numerov's method.

On the mass basis, the in-medium Hamiltonian can be transformed into,
\begin{equation}\label{eq_hm}
H_m=U^\dagger H_M U = \begin{pmatrix}
-\frac{\Delta_{nn'}}{2} +\frac{V_\text{eff}(t)}{2}\cos2\theta & \frac{V_\text{eff}(t)}{2}\sin2\theta \\
\frac{V_\text{eff}(t)}{2}\sin2\theta & \frac{\Delta_{nn'}}{2} - \frac{V_\text{eff}(t)}{2}\cos2\theta
\end{pmatrix}.
\end{equation}
Assuming a uniform oscillatory magnetic field $B(t)=B_1 \cos(\omega t)$ and $B_1 < 1$ Tesla so that $V_\text{eff} \ll \Delta_{nn'}$, we can omit the B-field dependence in the diagonal terms in Eq. \ref{eq_hm} and it leads immediately to Rabi resonant oscillations between the two mass eigenstates of ordinary and mirror neutrons. The resulting Rabi frequency is approximately
\begin{equation}\label{eq_rabifreq}
\Omega_R \simeq \frac{V_1}{2} \sin2\theta
\end{equation}
where $V_1=-\vec{\mu}_N \cdot \vec{B_1}$. Since the ordinary-mirror neutron mixing angle is so small, we obtain the transition probability near the resonance as follows,
\begin{equation}\label{eq_rabiprob}
P_{nn'}(t) \simeq P_{12}(t) = \frac{\Omega_R^2}{\Omega_R^2 +\Delta\omega^2} \sin^2(\frac{1}{2}\sqrt{\Omega_R^2+\Delta\omega^2} t)
\end{equation}
where $\Delta\omega = \omega - \Delta_{nn'}$ requires a resonance frequency of about 1.59 GHz assuming $\Delta_{nn'} = 6.578 \times 10^{-6}$ eV \cite{tan2020d}. A more complete analytical solution, which retains the oscillatory diagonal terms of Eq. \ref{eq_hm} and the fast oscillations of the probability, is derived in Appendix \ref{app1} (see Eqs. \ref{eq_app_prob}, \ref{eq_app_avg}, and \ref{eq_app_unpol}).

\section{Detection of Rabi resonant oscillations\label{detect}}

Creating an oscillatory magnetic field at the predicted resonance frequency of \(1.59\,\mathrm{GHz}\), with a field strength high enough to produce a measurable additional loss channel, is a non-trivial challenge. Birdcage (BC) resonators have been used to create oscillating fields at frequencies of order \(10\)--\(100\,\mathrm{MHz}\) \cite{hayes1985,ahmad2020}, substantially below the frequency required for the parameters considered here. More recently, a BC resonator operating near \(1.5\,\mathrm{GHz}\) has been demonstrated over a several-millilitre sample volume \cite{ALTENHOF2024107788}. The UCNA ultracold-neutron (UCN) spin flipper uses a BC resonator to create an oscillating magnetic field that drives transitions between neutron spin states near \(29\,\mathrm{MHz}\) \cite{holley2012}. We propose adapting this approach to drive ordinary--mirror neutron transitions within a UCN storage chamber, where enhanced conversion could be measured as an additional loss channel.

\begin{figure}[htbp]
\centering
\begin{tikzpicture}[
    scale=0.9,
    >=Latex,
    every node/.style={font=\small}
]

\fill[cyan!5] (-1.2,0) rectangle (1.2,5);
\draw[thick] (-1.2,0) -- (-1.2,5);
\draw[thick] (1.2,0) -- (1.2,5);
\draw[thick] (0,5) ellipse (1.2 and 0.3);
\draw[thick] (-1.2,0)
    arc[start angle=180,end angle=360,
        x radius=1.2,y radius=0.3];
\draw[dashed] (-1.2,0)
    arc[start angle=180,end angle=0,
        x radius=1.2,y radius=0.3];

\draw[orange!80!black,thick]
    (0,-0.15) ellipse (1.6 and 0.45);
\draw[orange!80!black,thick]
    (0,5.15) ellipse (1.6 and 0.45);

\foreach \x/\y in {-1.6/0,-1.386/-0.225,-0.8/-0.39,0.8/-0.39,1.386/-0.225,1.6/0}{
    \draw[orange!80!black,thick]
        (\x,{\y-0.15}) -- (\x,{\y+5.15});
}

\foreach \y in {1.6,2.5,3.4}{
    \draw[blue!75!black,thick,<->]
        (-0.65,\y) -- (0.65,\y);
}
\node[blue!75!black,fill=cyan!5]
    at (0,3.95) {$B_{\mathrm{1}}(t)$};
\node[align=left,anchor=west] at (3.0,0.65) {UCN storage chamber};
\draw[black!65] (1.22,0.65) -- (2.8,0.65);

\path[fill=white] (-2.6,-1.65) -- (0.15,-1.65)
    -- (0.15,0.05) -- (-0.15,0.05)
    -- (-0.15,-1.35) -- (-2.6,-1.35) -- cycle;
\draw[thick] (-2.6,-1.65) -- (0.15,-1.65) -- (0.15,0.05);
\draw[thick] (-2.6,-1.35) -- (-0.15,-1.35) -- (-0.15,0.05);
\node[draw,fill=blue!4,minimum width=1.5cm,
      minimum height=0.85cm,align=center,anchor=east]
      at (-2.6,-1.5) {UCN\\source};
\draw[thick,->] (-2.25,-1.5) -- (-0.65,-1.5);
\draw[thick,->] (0,-1.2) -- (0,-0.85);
\node[below] at (-0.5,-1.8) {UCN delivery guide};
\draw[thick] (-0.3,-0.7) -- (0.3,-0.7);
\node[anchor=west] at (3.0,-0.75) {Inlet valve};
\draw[black!65] (0.32,-0.7) -- (2.8,-0.75);

\node[align=left,anchor=west] at (3.0,4.65) {Birdcage resonator};
\draw[orange!80!black] (1.6,4.35) -- (2.4,4.65) -- (2.8,4.65);

\draw[orange!80!black,thick]
    (1.6,2.5) -- (3.0,2.5);
\node[draw,align=center,anchor=west,inner sep=6pt] at (3.0,2.5)
    {RF source\\and amplifier};

\draw[thick,->] (-4.1,4) -- (-4.1,3);
\node[left] at (-4.1,3.5) {$g$};
\draw[<->] (-2.8,0) -- (-2.8,5);
\node[rotate=90,above] at (-2.8,2.5) {$l=1\,\mathrm{m}$};
\draw[->] (0,5) -- (1.2,5);
\node[above] at (0,5.85) {$r=0.05\,\mathrm{m}$};

\end{tikzpicture}
\caption{Schematic of the proposed UCN storage experiment.
The birdcage resonator generates an oscillatory magnetic field
along a fixed direction. UCNs enter through the bottom guide.
The field frequency and amplitude are varied to search for
additional neutron losses near resonance.
The resonator and RF connection are illustrative. Not to scale.}
\label{fig:apparatus}
\end{figure}
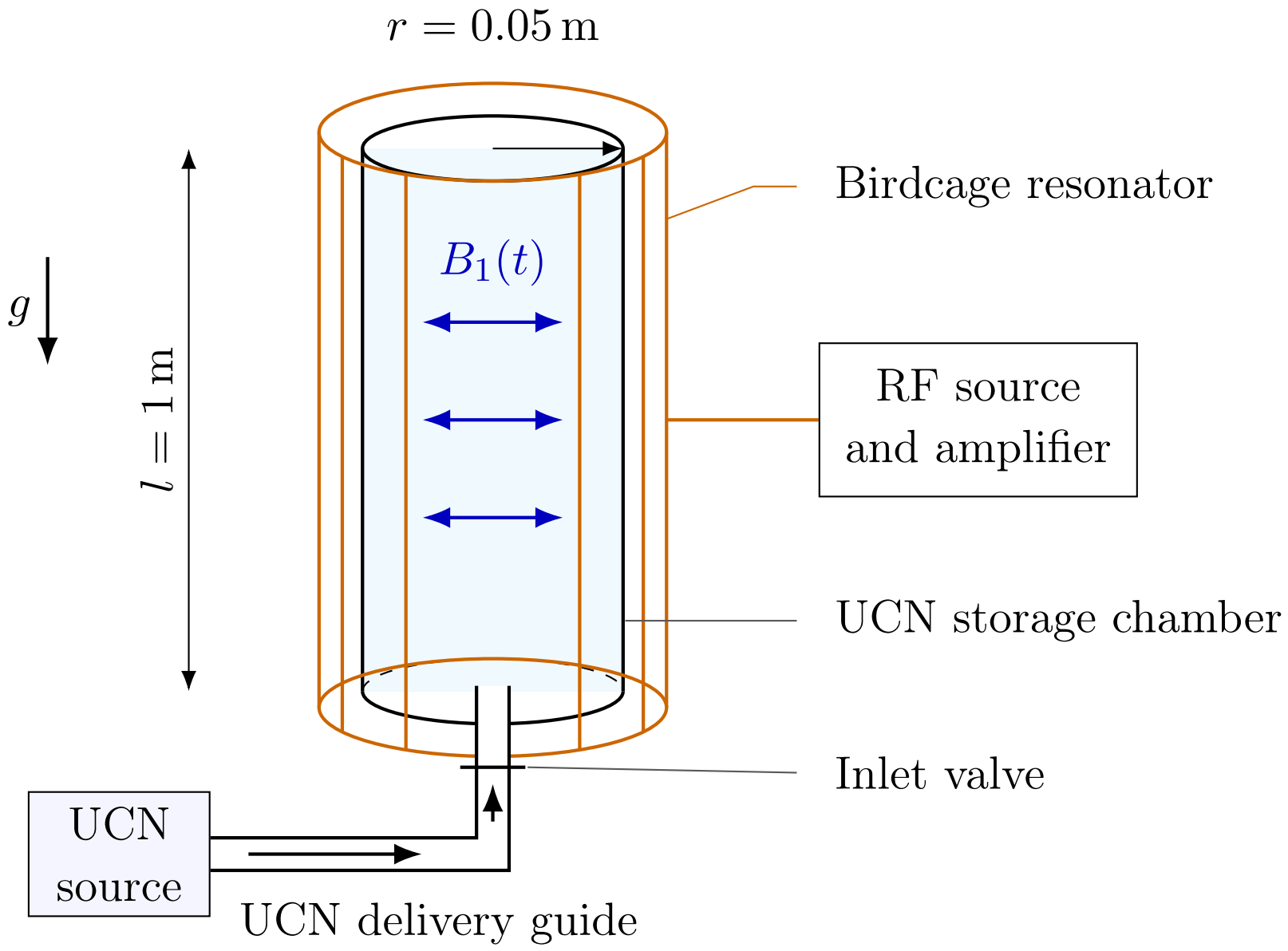

The proposed experiment is shown schematically in Fig.~\ref{fig:apparatus}. In many neutron lifetime and related experiments, UCNs have been stored in cylindrical wall bottles and magnetic traps \cite{Bison2022,huffman2000,leung2016,auler2024}. Guided by these storage designs, we propose a vertically oriented cylindrical chamber \(1\,\mathrm{m}\) long with an internal radius of \(0.05\,\mathrm{m}\), coupled to a specialized high-frequency birdcage (BC) resonator. For magnetic-trap operation, a static holding field \(B_0\), with \(B_0>B_1\), could help preserve neutron spin polarization and reduce spin-flip losses that might eject neutrons from the trap. The frequency and amplitude of the oscillatory field \(B_1\) would be varied to drive $n$-$n'$ transitions. After filling the chamber, neutrons would be stored for different durations before the survivors are counted to determine the apparent storage lifetime. Scanning the driving frequency around resonance would allow a search for enhanced neutron losses. We estimate this signal using numerical simulations of neutron trajectories and ordinary--mirror neutron evolution within the chamber.

For small ordinary--mirror mixing, an energy mismatch between the two states suppresses conversion. An applied ordinary magnetic field modifies this mismatch through the ordinary neutron's magnetic moment, while the mirror neutron has no direct coupling to that field. We neglect the mirror magnetic field, assume spin-preserving mixing, and take the applied field to have a fixed direction, so that the two spin projections evolve independently as two-state ordinary--mirror systems. An oscillatory magnetic field along the fixed quantization axis preserves the neutron spin projection but periodically shifts the ordinary neutron energy. Through ordinary--mirror mixing, this perturbation can drive transitions between the energy eigenstates. For weak driving, resonance occurs when the driving frequency matches their energy separation in the static background field. With negligible static bias, this condition becomes \(hf \simeq |\Delta_{nn'}|\), corresponding to approximately \(0.73\)--\(2.90\,\mathrm{GHz}\) for the adopted splitting range. Scanning the frequency therefore provides a way to precisely measure the mass splitting parameter. Resonantly enhanced conversion could then produce a frequency-dependent increase in neutron storage losses.

In addition to the analytical approach shown in Appendix \ref{app1}, the time evolution of the two-state system can also be calculated using a fourth-order commutator-free exponential integrator (CF4) \cite{BLANES20061519}. For the spatially uniform harmonic field considered here, the Hamiltonian is periodic with period \(T=1/f\). The one-period propagator, \(U_T\), was calculated numerically and raised to an integer power to propagate the state over complete periods. The remaining fraction of a period was propagated separately, giving
\[
|\psi(t)\rangle=U_r(U_T)^N|\psi(0)\rangle,
\qquad t=NT+r,\quad 0\leq r<T,
\]
where \(N\) is the number of complete periods and \(U_r\) is the propagator over the remaining interval, evaluated with the same initial driving phase.

\begin{figure}[htbp]
    \centering

    \begin{subfigure}[t]{0.48\textwidth}
        \centering
        \includegraphics[width=\linewidth]{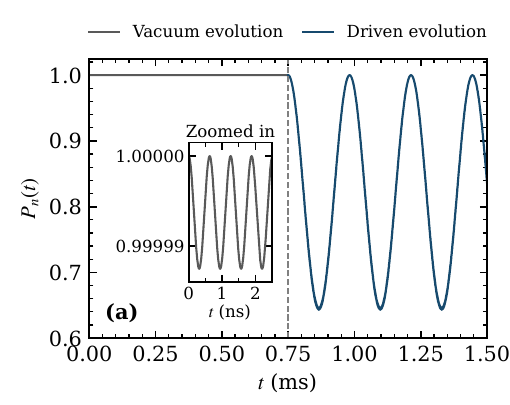}
        \phantomsubcaption
        \label{fig:neutron_probability}
    \end{subfigure}\hfill
    \begin{subfigure}[t]{0.48\textwidth}
        \centering
        \includegraphics[width=\linewidth]{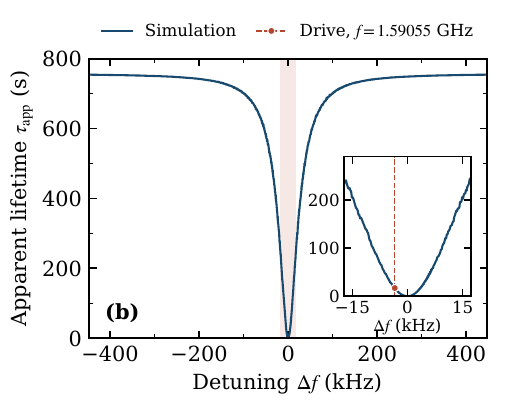}
        \phantomsubcaption
        \label{fig:lifetime_vs_detuning}
    \end{subfigure}

    \caption{\textbf{(a)} Neutron survival before and after a \(0.10\,\mathrm{T}\) drive at \(1.59055\,\mathrm{GHz}\) is switched on at \(0.75\,\mathrm{ms}\). The inset shows vacuum oscillations. \textbf{(b)} Apparent storage lifetime versus detuning at \(B_1=10\,\mathrm{mT}\). The inset magnifies the shaded interval, and the red marker and dashed line indicate the drive frequency in (a).}
    \label{fig:driven_neutron_results}
\end{figure}

Figure~\ref{fig:neutron_probability} shows the ordinary-neutron survival probability \(P_n(t)=|\langle n|\psi(t)\rangle|^2\) during vacuum and driven evolution for polarized neutrons. We use \(f=1.59055\,\mathrm{GHz}\) as a representative near-resonant drive frequency, with the enhanced-loss feature shown in Fig.~\ref{fig:lifetime_vs_detuning}. Relative to \(f_0=|\Delta_{nn'}|/h\simeq1.59055346\,\mathrm{GHz}\), this gives \(\Delta f=f-f_0=-3.46\,\mathrm{kHz}\), or an angular-frequency detuning \(\Delta\omega=2\pi\Delta f\simeq-2.17\times10^4\,\mathrm{rad\,s^{-1}}\). During vacuum evolution, the ordinary-neutron probability remains close to unity on the scale shown, with the small oscillations visible in the inset. After the field is applied at \(t=0.75\,\mathrm{ms}\), pronounced population oscillations appear, and the ordinary-neutron probability falls to as low as \(\sim 0.64\). This illustrates enhanced ordinary--mirror conversion under near-resonant driving. For these parameters, the numerical time-averaged conversion probability agrees well with the analytical prediction in Eq.~\ref{eq_app_avg}, and a similar check for unpolarized neutrons was in agreement with Eq.~\ref{eq_app_unpol}.

The apparent storage lifetime in a cylindrical chamber, as shown in in Fig.~\ref{fig:apparatus}, was then numerically simulated using Monte Carlo neutron trajectories. An isotropic velocity distribution was used, with a speed distribution proportional to \(v^2\) and a kinetic-energy cutoff of \(100\,\mathrm{neV}\). Neutrons moved under gravity and, having insufficient vertical kinetic energy to reach the upper boundary, turned back before reaching it. The wavefunction was propagated between successive wall collisions.

At each collision, the mirror component was taken to be lost, while the surviving component was projected onto the ordinary neutron state. The current magnetic-field phase was used for the next propagation, preserving the field phase across collisions. The survival probabilities were multiplied across successive collisions to obtain a survival weight for each trajectory. Beta decay was also included using a neutron lifetime of \(887.7\,\mathrm{s}\) measured with the beam approach \cite{Yue2013}.

\begin{figure}[htbp]
    \centering
    \includegraphics[width=0.75\linewidth]{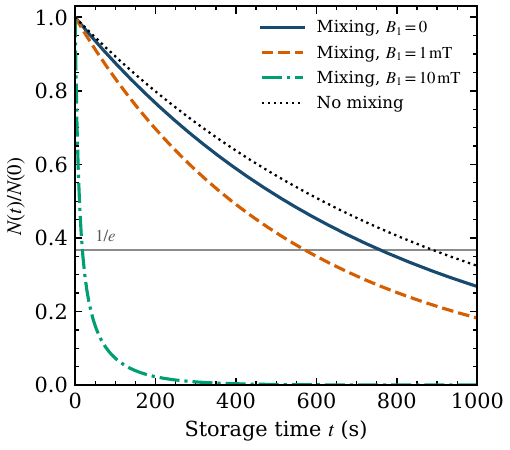}
    \caption{Simulated surviving neutron fraction as a function of storage time for \(\Delta_{nn'}=6.578\times10^{-6}\,\mathrm{eV}\) and \(\sin^2(2\theta)=1.25\times10^{-5}\). The mixing cases use oscillatory-field amplitudes of \(0\), \(1\), and \(10\,\mathrm{mT}\). The driven cases use a frequency of \(1.59055\,\mathrm{GHz}\), slightly detuned from resonance. The dotted curve shows beta decay alone, with \(\tau_\beta=887.7\,\mathrm{s}\). Wall interactions are treated using the projection-loss prescription described in the text, with the RF phase retained across successive flights.}
    \label{fig:lifetime_comparison}
\end{figure}

Figure~\ref{fig:lifetime_comparison} shows the relative number of surviving neutrons for different oscillatory magnetic-field amplitudes. With no mixing, the population decreases through beta decay alone. Including ordinary--mirror mixing introduces additional losses, and the driven cases show a faster decrease as the field amplitude is increased.

\begin{figure}[htbp]
    \centering

    \begin{subfigure}[t]{0.48\textwidth}
        \centering
        \includegraphics[width=\linewidth]{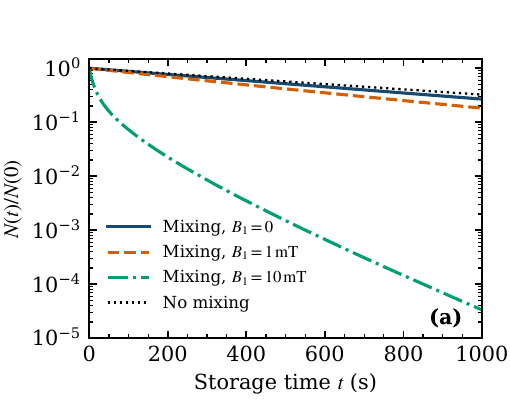}
        \label{fig:lifetime_log}
        \phantomsubcaption
    \end{subfigure}\hfill
    \begin{subfigure}[t]{0.48\textwidth}
        \centering
        \includegraphics[width=\linewidth]{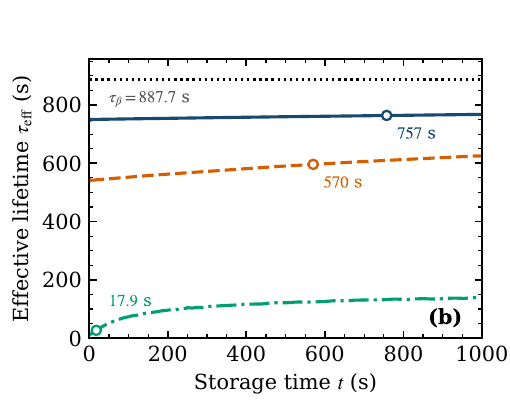}
        \label{fig:lifetime_effective}
        \phantomsubcaption
    \end{subfigure}

    \caption{Neutron storage with \(n\)--\(n'\) mixing at \(f=1.59055\,\mathrm{GHz}\) (\(3.46\,\mathrm{kHz}\) below  resonance). \textbf{(a)} Survival fraction on a logarithmic scale for \(B_1=0\), \(1\,\mathrm{mT}\), and \(10\,\mathrm{mT}\). \textbf{(b)} Effective lifetime for the same cases. Dotted lines show the \(\beta\)-decay-only reference. Open circles mark \(t=\tau_{\mathrm{app}}\) for each \(B_1\), with the corresponding storage times labeled.}
    \label{fig:lifetime_deviation}
\end{figure}

The apparent storage time, \(\tau_{\mathrm{app}}\), is defined as the time at which the surviving neutron population falls to \(1/e\) of its initial value,
\begin{equation}
    \frac{N(\tau_{\mathrm{app}})}{N(0)} = \frac{1}{e}.
    \label{eq:storage_time_one_over_e}
\end{equation}
This definition does not assume an exponential decay, which matters because mixing makes the decay non-exponential as shown in Fig.~\ref{fig:lifetime_deviation}. A neutron is lost when its mirror-state component reaches a wall, so faster neutrons, which collide with the walls more often, are lost more quickly. The surviving population is therefore a sum of exponentials with different decay rates, and its effective lifetime,
\[
\tau_{\mathrm{eff}}^{-1}(t) = -\,\mathrm{d}\ln N/\mathrm{d}t = \tau_\beta^{-1} + \bar{p}\,\langle\nu\rangle_t,
\]
where \(\bar{p}\) is the mean mixing loss probability per wall collision and \(\langle\nu\rangle_t\) the mean collision rate of the neutrons still stored, increases with time as the fastest neutrons are removed and the spectrum shifts towards slower ones. This appears as the upward bend in Fig.~\ref{fig:lifetime_deviation}(a) and the rise of \(\tau_{\mathrm{eff}}\) in Fig.~\ref{fig:lifetime_deviation}(b).

For a single exponential, \(\tau_{\mathrm{app}}\) equals the lifetime; otherwise it is a harmonic average of \(\tau_{\mathrm{eff}}(t)\) over \(0 < t < \tau_{\mathrm{app}}\) and so reflects the early part of the decay. For \(B_1 = 1\,\mathrm{mT}\), \(\tau_{\mathrm{app}} = 570\,\mathrm{s}\), while \(\tau_{\mathrm{eff}}\) rises from \(540\) to \(625\,\mathrm{s}\) over \(1000\,\mathrm{s}\) of storage. The difference is much larger for \(B_1 = 10\,\mathrm{mT}\): rapid early losses give \(\tau_{\mathrm{app}} \approx 18\,\mathrm{s}\), although the neutrons that survive longer decay with \(\tau_{\mathrm{eff}} \approx 141\,\mathrm{s}\) by \(t = 1000\,\mathrm{s}\).

The numerical robustness of the simulations was verified by doubling the number of CF4 steps per driving period from \(300\) to \(600\), using the same neutron trajectories. Across the amplitude and frequency scans, the change in \(\tau_{\mathrm{app}}\) was less than \(3.1\times10^{-6}\,\mathrm{s}\), below the estimated Monte Carlo standard error at every scan point. Each simulation used \(2000\) trajectories, with the same random seed retained between scan points. Monte Carlo standard errors were propagated to the interpolated crossing time, including the covariance between the two neighboring survival estimates. Monte Carlo standard errors are smaller than the line width at the plotted scale and are not visible; they do not include uncertainty in the physical model.

\begin{figure}[htbp]
    \centering
    \includegraphics[width=0.75\linewidth]{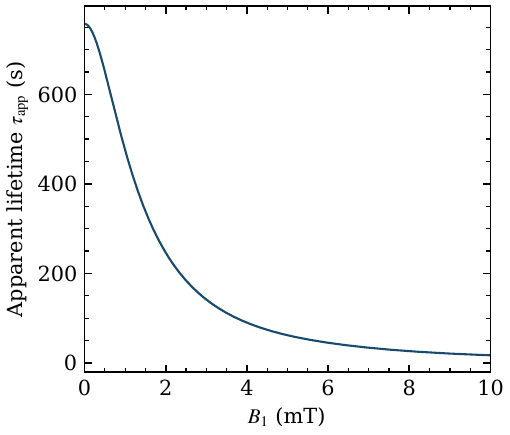}
    \caption{
    Apparent lifetime versus oscillatory-field amplitude at
    \(f=1.59055\,\mathrm{GHz}\), for
    \(\Delta_{nn'}=6.578\times10^{-6}\,\mathrm{eV}\),
    \(\sin^2(2\theta)=1.25\times10^{-5}\), and
    \(\tau_\beta=887.7\,\mathrm{s}\).
    The uncertainty band is smaller than the line width at this scale.
    }
    \label{fig:lifetime_vs_B}
\end{figure}

Over the range shown in Fig.~\ref{fig:lifetime_vs_B}, increasing the oscillatory magnetic-field amplitude monotonically decreases \(\tau_{\mathrm{app}}\) for a fixed driving frequency. Stronger achievable fields therefore make the predicted conversion-loss signal more measurable.

\begin{figure}[htbp]
    \centering
    \includegraphics[width=0.75\linewidth]{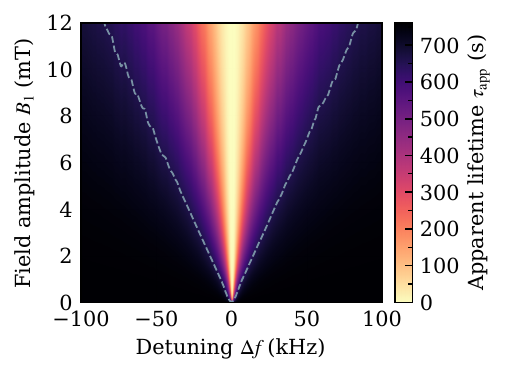}
    \caption{Simulated apparent storage lifetime \(\tau_{\mathrm{app}}\) in seconds versus oscillatory-field amplitude and detuning from \(f_0=1.59055346\,\mathrm{GHz}\). The dashed contour marks \(\tau_{\mathrm{app}}=657\,\mathrm{s}\), a \(100\,\mathrm{s}\) reduction from the zero-field lifetime.}
    \label{fig:lifetime_map}
\end{figure}

To examine the amplitude and frequency dependence together, Fig.~\ref{fig:lifetime_map} shows the apparent lifetime across both parameters. Stronger driving extends the region of short lifetimes to larger detunings, relaxing the frequency tuning needed to produce substantial conversion losses. In particular, the reduction in apparent lifetime in Fig.~\ref{fig:lifetime_vs_detuning} for $B_1=10$ mT shows a full width at half maximum (FWHM) of approximately \(51\,\mathrm{kHz}\), making a coarse frequency scan feasible.  To reduce computation time, the 2D scan used 500 Monte Carlo trajectories per point. Small irregularities along the contour are consistent with statistical fluctuations from this finite sample.

In an experiment, the lifetime measured at \(B_1=0\) can serve as the reference for a frequency scan with the drive on. In addition to the effects of the $n$-$n'$ oscillation model, the zero-field lifetime may differ from the expected value of \(\tau_\beta\) because of setup imperfections, uncertainty in the neutron energy spectrum, or other unexpected losses. Using the measured zero-field lifetime as a reference reduces sensitivity to losses common to the drive-off and drive-on measurements. Detectability can then be assessed through the deviation from this reference. 

The zero-field lifetime calculated by our model is \(757\,\mathrm{s}\). The two branches of the dashed contour in Fig.~\ref{fig:lifetime_map} mark \(\tau_{\mathrm{app}}=657\,\mathrm{s}\), enclosing the region where the model predicts a drive-dependent reduction of at least \(100\,\mathrm{s}\). At \(B_1=10\,\mathrm{mT}\), the two branches of the dashed contour cross at \(\Delta f\simeq-69.7\,\mathrm{kHz}\) and \(+70.8\,\mathrm{kHz}\), giving a detuning range of approximately \(140\,\mathrm{kHz}\) over which the predicted reduction exceeds \(100\,\mathrm{s}\).

This threshold illustrates how a coarse frequency scan could resolve a drive-dependent reduction without requiring a high-precision measurement of the absolute lifetime. A reproducible lifetime dip relative to the baseline \(\tau_{\text{app}}(B_1=0)\) near the predicted resonance that broadens with increasing \(B_1\) would provide a test of a feature unique to this model. In some regions of the \(B_1\)–\(\Delta f\) plane, the predicted drop is large enough that it could be statistically significant even with modest precision in the lifetime measurements. 

\section{Conclusions and Outlook\label{outlook}}
We have derived the resonance condition for Rabi-driven oscillations between ordinary and mirror neutrons in the mixing model of Refs.~\cite{tan2019,tan2023a}. The Rabi frequency is \(\Omega_R\simeq\tfrac12|\mu_N|B_1\sin2\theta/\hbar\), and resonance occurs when \(\hbar\omega\simeq|\Delta_{nn'}|\). For \(\Delta_{nn'}=6.578\times10^{-6}\,\mathrm{eV}\), this corresponds to \(f_0\simeq1.59\,\mathrm{GHz}\) \cite{tan2020d}. A field of a few millitesla could therefore probe a mass splitting that would require a static field of  \(\gtrsim 100\,\mathrm{T}\). In the proposed experiment, UCNs are stored inside a birdcage resonator, and conversion appears as a reduction in the apparent storage lifetime \(\tau_{\mathrm{app}}\), the time for the population to fall to \(1/e\). Our simulations show a resonant dip in \(\tau_{\mathrm{app}}\) with a FWHM of about \(51\,\mathrm{kHz}\) at \(B_1=10\,\mathrm{mT}\), which broadens as \(B_1\) increases.

The $n$-$n'$ loss channel would lead to non-exponential decay. These additional losses could be probed by comparing the logarithms of neutron counts measured with and without the oscillating field. The difference is expected to be largest near resonance, although smaller differences away from resonance may also be detectable, depending on the counting precision and the control of other storage losses.

Producing and scanning the required field throughout a storage chamber will be challenging. A birdcage (BC) resonator has generated fields near this frequency, but only over a few millilitres \cite{ALTENHOF2024107788}, whereas the proposed chamber is about \(8\,\mathrm{L}\). The resonator must provide a sufficiently strong field over the storage volume and allow a frequency scan across the predicted resonance at a given \(B_1\) field. A full-size design will need to be tested for its field strength, frequency response, and heating.

The neutron polarization also affects the resonance. The two spin states see oscillating potentials of equal size and opposite sign, \(\pm V_1\). Without a static field, they convert at the same rate, as in Eq.~\ref{eq_app_unpol}, and are typically used in material UCN traps. On the other hand, magnetic traps require a static holding field \(B_0\) to preserve a neutron's polarization as a low-field seeker during storage. The holding field would not only shift the resonance, but also spread the resonance over a wide frequency range due to its non-uniformity. This could make the signal easier to find without precise frequency tuning, but it would reduce the loss at any single frequency and make \(\Delta_{nn'}\) harder to determine.

The effect of realistic field non-uniformity on conversion and storage losses has not been studied here. Future work could use measured or simulated field maps to study its effect on neutron trajectories. If resonator constraints require a smaller chamber, fewer neutrons would be stored, reducing counting statistics. The shorter mean free-flight path would also increase the rate of wall collisions and could increase conversion losses. The net effect should be evaluated for each chamber size because the conversion probability also depends on flight time and RF phase.

\begin{acknowledgments}
This work is supported in part by the faculty research support program at the University of Notre Dame. C.H. gratefully acknowledges the Naughton Foundation for scholarship support and funding for a research internship at the University of Notre Dame, during which the discussions that motivated this research began.
\end{acknowledgments}

\appendix
\section{Analytical solutions to Rabi $n$--$n'$ oscillations \label{app1}}
We can rewrite the in-medium Hamiltonian of Eq. \ref{eq_hm} using Pauli matrices as follows,
\begin{equation}\label{eq_hmsig}
H_m=\left(-\frac{\Delta_{nn'}}{2} +\frac{V_1}{2}\cos2\theta\cos(\omega t)\right) \sigma_z + \frac{V_1}{2}\sin2\theta\cos(\omega t)\sigma_x
\end{equation}
where $V_1 = -\vec{\mu}_N \cdot \vec{B_1}$.

Using $\Delta_{nn'} = \omega - \Delta\omega$, the coefficient of $\sigma_z$ can be split into a part that follows the driving field and a constant detuning,
\begin{equation}\label{eq_app_split}
H_m = \left(-\frac{\dot\Phi(t)}{2} + \frac{\Delta\omega}{2}\right)\sigma_z + \frac{V_1}{2}\sin2\theta\cos(\omega t)\,\sigma_x,
\end{equation}
where the phase $\Phi(t)$ and the modulation index $z$ are defined by
\begin{equation}\label{eq_app_phi}
\Phi(t) = \int_0^t \left(\omega - V_1\cos2\theta\cos\omega t'\right) dt' = \omega t - z\sin\omega t, \quad z = \frac{V_1\cos2\theta}{\omega}.
\end{equation}

We now transform to a rotating frame that removes the first term of Eq. \ref{eq_app_split} by writing $\psi(t) = e^{i\Phi(t)\sigma_z/2}\,\tilde\psi(t)$, where $\psi = (\psi_{n1},\psi_{n2})^T$ on the mass basis. Since $\Phi(0)=0$, the two frames coincide at $t=0$. Substituting into the Schr\"{o}dinger equation and using $e^{-i\Phi\sigma_z/2}\sigma_\pm e^{i\Phi\sigma_z/2} = e^{\mp i\Phi}\sigma_\pm$ with $\sigma_\pm = (\sigma_x \pm i\sigma_y)/2$, we obtain $i\partial_t\tilde\psi = \tilde H\tilde\psi$ with
\begin{equation}\label{eq_app_hrot}
\tilde H(t) = \frac{\Delta\omega}{2}\sigma_z + \frac{V_1}{2}\sin2\theta\cos(\omega t)\left(e^{-i\Phi(t)}\sigma_+ + e^{i\Phi(t)}\sigma_-\right).
\end{equation}
The off-diagonal coupling can be expanded with the Jacobi-Anger identity $e^{iz\sin\omega t} = \sum_{n=-\infty}^{\infty} J_n(z)e^{in\omega t}$,
\begin{equation}\label{eq_app_ja}
\cos(\omega t)\, e^{-i\Phi(t)} = \frac{1}{2}\left(1+e^{-2i\omega t}\right)\sum_{n=-\infty}^{\infty} J_n(z)e^{in\omega t}.
\end{equation}
Near resonance, $|\Delta\omega| \ll \omega$, and for a weak coupling, $V_1\sin2\theta \ll \omega$, only the non-oscillating terms ($n=0$ and $n=2$) of Eq. \ref{eq_app_ja} contribute appreciably to the evolution. All other terms oscillate at multiples of $\omega$ and average out, a rotating-wave approximation (RWA) whose leading corrections are of relative order $\Omega_R/\omega$ (the Bloch-Siegert shift). With the identity $J_0(z) + J_2(z) = 2J_1(z)/z$, the rotating-frame Hamiltonian becomes time independent,
\begin{equation}\label{eq_app_hrwa}
\tilde H \simeq \frac{\Delta\omega}{2}\sigma_z + \frac{\Omega_R}{2}\sigma_x = \frac{\Omega}{2}\left(\cos\chi\,\sigma_x + \sin\chi\,\sigma_z\right),
\end{equation}
with the effective Rabi frequency 
\begin{equation}\label{eq_app_freq}
\Omega_R = \tfrac{V_1\sin2\theta}{2}\tfrac{2J_1(z)}{z}, 
\end{equation}
where the generalized Rabi frequency $\Omega = \sqrt{\Omega_R^2+\Delta\omega^2}$, and the tilt angle $\chi$ defined by $\cos\chi = \Omega_R/\Omega$ and $\sin\chi = \Delta\omega/\Omega$. Since $2J_1(z)/z = 1 - z^2/8 + \dots$ and $|z| \sim |V_1/\Delta_{nn'}| \ll 1$, $\Omega_R$ reduces to Eq. \ref{eq_rabifreq} of the main text. The evolution operator in the rotating frame is then simply
\begin{equation}\label{eq_app_urot}
\tilde U(t) = e^{-i\tilde H t} = \cos\frac{\Omega t}{2} - i\sin\frac{\Omega t}{2}\left(\cos\chi\,\sigma_x + \sin\chi\,\sigma_z\right).
\end{equation}

For a neutron initially in the ordinary state, Eq. \ref{eq_umix} gives $\psi(0) = (\cos\theta, \sin\theta)^T$ on the mass basis, and the wavefunction at time $t$ is $\psi(t) = e^{i\Phi(t)\sigma_z/2}\,\tilde U(t)\,\psi(0)$. Projecting onto the mirror neutron state, $\psi_{n'} = -\sin\theta\,\psi_{n1} + \cos\theta\,\psi_{n2}$, and collecting terms with $\sin^2\theta\, e^{\pm i\Phi/2} - \cos^2\theta\, e^{\mp i\Phi/2} = -\cos2\theta\cos\tfrac{\Phi}{2} \pm i\sin\tfrac{\Phi}{2}$, we obtain the transition amplitude
\begin{eqnarray}\label{eq_app_amp}
\psi_{n'}(t) &=& -\cos\chi\,\sin\tfrac{\Omega t}{2}\,\sin\tfrac{\Phi(t)}{2} \nonumber\\
&& - i\left[\cos\chi\,\cos2\theta\,\sin\tfrac{\Omega t}{2}\,\cos\tfrac{\Phi(t)}{2} + \sin2\theta\left(\cos\tfrac{\Omega t}{2}\,\sin\tfrac{\Phi(t)}{2}-\sin\chi\,\sin\tfrac{\Omega t}{2}\,\cos\tfrac{\Phi(t)}{2}\right)\right].
\end{eqnarray}

Therefore, the transition probability $P_{nn'}(t) = |\psi_{n'}(t)|^2$ for neutrons of a single fixed polarization (which is determined by $V_1$) is
\begin{eqnarray}\label{eq_app_prob}
P_{nn'}(t) &=& \left[\cos\chi\,\sin\tfrac{\Omega t}{2}\,\sin\tfrac{\Phi(t)}{2}\right]^2 + \nonumber\\ &&\left[\cos\chi\,\cos2\theta\,\sin\tfrac{\Omega t}{2}\,\cos\tfrac{\Phi(t)}{2} + \sin2\theta\left(\cos\tfrac{\Omega t}{2}\,\sin\tfrac{\Phi(t)}{2}-\sin\chi\,\sin\tfrac{\Omega t}{2}\,\cos\tfrac{\Phi(t)}{2}\right)\right]^2.
\end{eqnarray}
As a check, in the absence of the driving field ($V_1\to 0$), we have $\Omega_R\to 0$, $\sin\chi\to\pm 1$ for $\Delta\omega \gtrless 0$, $\Omega\to|\Delta\omega|$, and $\Phi\to\omega t$, so that $P_{nn'}(t) \to \sin^22\theta\sin^2\tfrac{(\omega-\Delta\omega)t}{2}$ and Eq. \ref{eq_app_prob} reduces to the vacuum oscillation probability of Eq. \ref{eq_prob}.

The phase $\Phi(t)$ varies at the fast frequency $\omega \simeq \Delta_{nn'}$, whereas $\Omega t$ varies slowly since $\Omega \ll \omega$. Writing $P_{nn'}(t)$ in terms of $\sin^2\tfrac{\Phi}{2} = \tfrac{1}{2}(1-\cos\Phi)$, $\cos^2\tfrac{\Phi}{2} = \tfrac{1}{2}(1+\cos\Phi)$, and $\sin\tfrac{\Phi}{2}\cos\tfrac{\Phi}{2} = \tfrac{1}{2}\sin\Phi$, and averaging over one period of the driving field with Bessel's integral,
\begin{equation}\label{eq_app_bessel}
\langle\cos\Phi\rangle = \frac{1}{2\pi}\int_0^{2\pi}\cos(\tau - z\sin\tau)\,d\tau = J_1(z), \quad \langle\sin\Phi\rangle = 0,
\end{equation}
we obtain
\begin{equation}
\langle P_{nn'}(t)\rangle = \tfrac{1}{2}\sin^22\theta\cos^2\!\tfrac{\Omega t}{2}\left(1-J_1\right) + \tfrac{1}{2}\left[\cos^2\!\chi\left(1-J_1\right) + \cos^2(2\theta+\chi)\left(1+J_1\right)\right]\sin^2\!\tfrac{\Omega t}{2},
\end{equation}
where $J_1 \equiv J_1(z)$. Using the identities $\cos^2\chi + \cos^2(2\theta+\chi) - \sin^22\theta = 2\cos\chi\cos2\theta\cos(2\theta+\chi)$ and $\cos^2(2\theta+\chi) - \cos^2\chi = -\sin2\theta\sin(2\theta+2\chi)$, the time-averaged oscillation probability that averages out the fast phase becomes
\begin{eqnarray}\label{eq_app_avg}
\langle P_{nn'}(t)\rangle &=& \tfrac{1}{2}\sin^22\theta + \cos\chi\,\cos2\theta\,\cos(2\theta+\chi)\sin^2\!\tfrac{\Omega t}{2} \nonumber\\
&& -\tfrac{1}{2}J_1(z)\sin2\theta\left[\sin2\theta\cos^2\!\tfrac{\Omega t}{2}+\sin(2\theta+2\chi)\sin^2\!\tfrac{\Omega t}{2}\right].
\end{eqnarray}

For unpolarized neutrons, the two spin states see opposite potentials, $\pm V_1$, with equal weight. Under $V_1 \to -V_1$, the quantities $z$, $\Omega_R$, $\cos\chi$, and $J_1(z)$ change sign, while $\Omega$, $\Delta\omega$, and $\sin\chi$ remain unchanged. Averaging Eq. \ref{eq_app_avg} over the two signs keeps only the even terms. With $\sin(2\theta+2\chi) = \sin2\theta\cos2\chi + 2\cos2\theta\sin\chi\cos\chi$, the time-averaged probability for unpolarized neutrons is,
\begin{eqnarray}\label{eq_app_unpol}
\langle P_{nn'}(t)\rangle_{\rm unpol} &=& \tfrac{1}{2}\sin^22\theta + \frac{\Omega_R\cos2\theta}{\Omega^2}\left[\Omega_R\cos2\theta-J_1(z)\sin2\theta\;\Delta\omega\right]\sin^2\!\frac{\Omega t}{2}.
\end{eqnarray}

\bibliography{rabi}

\end{document}